\documentclass[sigconf,nonacm]{acmart}
\AtBeginDocument{%
  }

\usepackage{booktabs}
\usepackage{tabularx}
\usepackage{array}

\begin{document}
\raggedbottom
\title{The Hidden Costs of Multimodal Learning. A Survey of Cost Reporting in Fusion, Alignment, and Missing-Modality Methods}

\author{Wooyoung Song}
\email{woosong@umich.edu}

\author{Nicholas Lu}
\email{nnlu@umich.edu}

\author{James Spielman}
\email{jamespi@umich.edu}


\begin{abstract}
Multimodal learning can improve prediction and robustness, but evaluating these benefits requires understanding the resources needed to obtain them. This survey examines cost reporting in multimodal fusion, cross-modal alignment, and missing-modality learning for human activity recognition, wearable and physiological monitoring, and related physical sensing applications. We organize resource requirements by cost dimension and lifecycle stage, distinguishing direct measurements, estimates, proxies, qualitative descriptions, and unreported information. The review examines reported costs, whether baselines support meaningful performance–resource comparisons, and whether methods reduce requirements or shift them between data collection, training, and inference. This analysis supports recommendations for more transparent and reproducible evaluation of multimodal sensing systems.
\end{abstract}


\begin{teaserfigure}
    \centering
    \includegraphics[width=\textwidth]{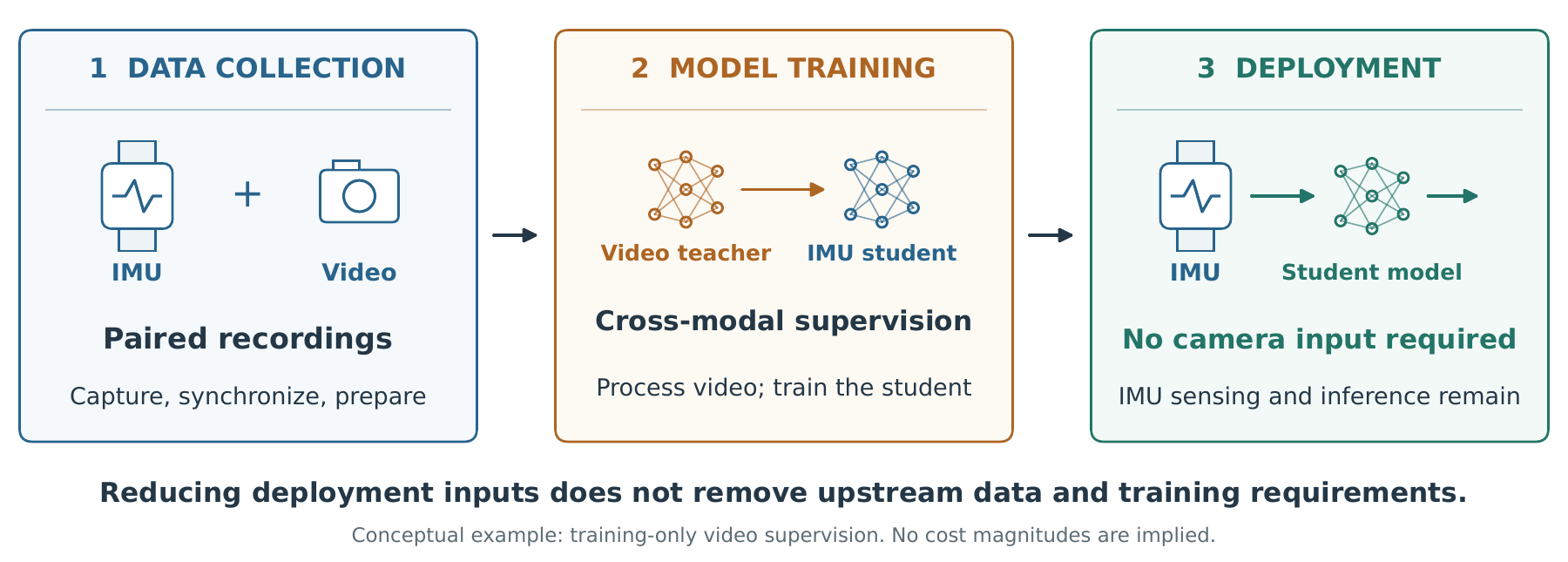}
    \caption{Resource requirements across the multimodal system
    lifecycle. Video supervision can support IMU-only deployment,
    but paired-data collection, synchronization, and video-guided
    training remain upstream requirements. Reducing deployment
    inputs does not necessarily reduce total lifecycle cost.}
    \Description{Three stages illustrate paired IMU and video
    collection, video-guided training of an IMU model, and
    deployment using only the IMU and trained model.}
    \label{fig:cost-lifecycle}
\end{teaserfigure}

\maketitle

\section{Introduction}
\subsection{Motivation}

Multimodal learning combines information from different sources to support prediction and representation learning~\cite{fernandez2026hotrgb, gersey2025sniffing}. In physical sensing, these sources can include inertial measurements, physiological signals, radio-frequency measurements, and acoustic or environmental observations~\cite{wang2026behav2need, yin2026abreath}. Their usefulness depends not only on the information each source provides, but also on how signals are collected, related, and processed. Established accounts of multimodal learning therefore distinguish challenges such as representation, alignment, fusion, and co-learning~\cite{baltrusaitis2017}.

Predictive performance alone, however, does not establish whether a multimodal approach is practical. An improvement in accuracy or F1 score must be interpreted alongside the resources required to obtain it. These resources can extend beyond the model to include sensing devices, data collection, annotation, synchronization, software integration, and ongoing maintenance. In longitudinal human sensing, Booth et al. describe practical challenges involving sensor deployment, communication, participant compliance, data loss, and device maintenance~\cite{booth2019}. Such requirements motivate examining the wider sensing pipeline when interpreting the benefits of a learning method.

The relevant resource boundary also changes across the system lifecycle. Figure~\ref{fig:cost-lifecycle} illustrates this distinction: removing video input at deployment does not remove the earlier requirements for paired recordings and video-guided training. Consider a system that uses several modalities during training but only one during inference. Removing an inference input may reduce deployment requirements while leaving the collection and training requirements associated with that input intact. Likewise, a method that reduces labeled-data requirements may still depend on collecting and pairing unlabeled sensor streams. These are illustrative possibilities, not evidence that either approach has higher total cost. They show why a saving should be associated with a particular resource, comparison system, and lifecycle stage.

This survey defines \emph{cost} as a set of resource requirements rather than a single monetary quantity. Training time, inference energy, memory, paired-data requirements, and human effort are distinct dimensions that need not change together. We also distinguish measured resources from estimates, indirect proxies, and qualitative descriptions. A parameter count, for example, describes model size but does not by itself establish end-to-end latency or engineering effort. An unreported resource requirement is treated as unknown, rather than as zero or as evidence of a large burden.

\subsection{Scope and Relationship to Prior Work}

We examine cost reporting in empirical studies of three overlapping technique families: fusion, cross-modal alignment, and missing-modality learning. The primary application scope is physical sensor learning for human activity recognition, wearable and physiological monitoring, and related IoT and embedded sensing tasks. Broader multimodal work is included selectively when it provides a relevant methodological or evaluation reference. Large-scale vision-language systems without a clear connection to this scope are outside the primary review.

The review concerns both method development and deployment. It asks what resources a method requires, which of those requirements are reported, and whether the evidence supports the claimed performance--resource trade-off. Temporal synchronization of physical streams is distinguished from alignment of learned representations, and modalities available during collection, training, and inference are recorded separately.

Prior work provides important foundations for this analysis. Baltru\v{s}aitis et al. organize multimodal learning around its central methodological challenges~\cite{baltrusaitis2017}. MultiBench explicitly incorporates time and space complexity alongside generalization and robustness in its evaluation framework~\cite{liang2021}. Resource-aware evaluation is therefore an established concern. Our focus is the completeness and comparability of reported resource evidence across sensing methods and lifecycle stages, including requirements outside model execution.

\subsection{Research Questions and Contributions}

The survey is organized around three questions:

\begin{enumerate}
\item \textbf{Reporting:} Which resource dimensions are measured, estimated, represented by proxies, discussed qualitatively, or left unreported?
\item \textbf{Lifecycle requirements:} How do fusion, alignment, and missing-modality methods introduce, reduce, or redistribute requirements across data preparation, development, training, and deployment?
\item \textbf{Comparability:} Do studies provide sufficiently matched baselines and measurement boundaries to interpret performance gains alongside incremental resource requirements?
\end{enumerate}

To address these questions, the review will use a common extraction framework for cost dimensions, lifecycle stages, and evidence quality. Its contribution is a traceable audit of reported evidence, supported where possible by within-study comparisons of performance and resources. The synthesis will distinguish demonstrated savings from partial evidence and unresolved requirements, and use these distinctions to develop practical reporting recommendations. The framework serves as an organizing tool; conclusions about reporting prevalence or the relative efficiency of technique families will depend on the completed paper-level audit.

\section{Background: Learning Techniques and an Expanded Definition of Cost}
\label{sec:framework}

\subsection{Three Technique Families}

Multimodal learning uses information from different sources to improve prediction or learned representations~\cite{baltrusaitis2017}. This survey examines three technique families. \emph{Fusion} combines sensor inputs, extracted features, or separate predictions. Attention, gating, and adaptive selection control which information contributes to the result. These methods can require separate encoders, additional processing, and joint optimization, which introduce costs beyond those of the final combination step.

\emph{Alignment} establishes correspondence between modalities. Temporal synchronization relates observations in physical time, while representation alignment relates the features learned from those observations. Due to this distinction, alignment requirements can involve both preparing synchronized recordings and training models on corresponding examples. Removing task labels does not remove the need to obtain those recordings, and reducing paired-data requirements does not necessarily reduce the amount of unimodal data used.

\emph{Missing-modality learning} addresses unavailable inputs through robust training, reconstruction, or adaptation. Related methods use additional modalities only during training to develop a model that later needs fewer inputs. An input masked in an experiment, a failed physical sensor, and a sensor intentionally omitted at deployment have different resource implications. We therefore distinguish the inputs available during collection, training, and inference.

These families overlap: a method can align representations, fuse them, and train with missing inputs. Studies may therefore receive multiple method labels. We also distinguish modalities from devices, since one device can supply several signal types and several devices can measure the same modality.

\subsection{Expanded Cost Taxonomy}

Cost includes the resources needed to obtain usable sensor data, develop a model, and operate the resulting system. Before training begins, hardware and infrastructure provide the sensing and computing platforms. Data acquisition requires recordings and participant involvement, while labeling can require annotators or expert supervision. Integration adds work such as implementing drivers, synchronizing streams, calibrating devices, and preparing model inputs. These requirements are distinct: the number of recordings does not establish the effort needed to collect or annotate them.

Model development introduces pretraining, architecture search, tuning, and training requirements, including execution time, memory, and energy. Deployment introduces recurring sensing, processing, storage, and communication costs. Reliability and maintenance add requirements such as recalibration, device recovery, and staff intervention. Longitudinal sensing studies illustrate why these activities matter alongside model execution~\cite{booth2019}.

We distinguish initial work from costs incurred during each training run, prediction, or period of operation. We also distinguish resources shared with a baseline from additional requirements introduced by the evaluated method. Alternative investments, such as improving a unimodal model, inform the trade-off when explicitly evaluated. Costs with different units are not combined into a universal score. A reduction in one dimension, such as parameter count, does not establish savings in another, such as energy or engineering effort.

\section{Review Methodology and Paper Coding}
\label{sec:methodology}

\subsection{Search and Eligibility}

The review draws on an initial collection of 51 candidate references, expanded through topic searches and citation tracing. Search concepts combine multimodal fusion, alignment, missing modalities, and sensor selection with terms concerning energy, computation, paired data, annotation, synchronization, and deployment. The primary scope is human activity recognition, wearable and physiological monitoring, and related physical sensing applications. Broader multimodal studies are retained as contextual comparisons when they illustrate a relevant resource requirement or evaluation method.

The reporting audit includes empirical studies with an identifiable learning technique, task, and sufficient inspected text to assess resource reporting. Numerical cost measurements and lower-modality baselines are not eligibility requirements: their absence is itself relevant to the audit. Surveys, benchmarks, and deployment frameworks are identified separately from primary method studies. Papers without sufficient accessible material remain unverified for the affected dimensions. The candidate pool is not treated as the final included sample.


\subsection{Reporting Evidence Codebook}
\label{sec:evidence-codebook}

We distinguish the following evidence types for each cost dimension:
\begin{description}
    \item[Measured:] An observed resource quantity with a stated boundary and context, such as elapsed training time on named hardware.
    \item[Estimated:] A numerical resource estimate explicitly calculated or modeled rather than directly observed.
    \item[Proxy:] An indirect indicator, such as parameters, operation counts, sensor counts, or labeled-example counts.
    \item[Qualitative:] A description of a resource requirement without a numerical quantity for that dimension.
    \item[Not reported:] No relevant statement or metric is found after adequate inspection of the specified material.
    \item[Unverified:] The relevant full text or supplementary material has not been sufficiently inspected to establish reporting status.
    \item[Not applicable:] The dimension does not apply to the evaluated configuration, with an explicit justification.
\end{description}

These categories apply to individual claims and dimensions, not whole papers. A study may measure processing energy while estimating acquisition energy, or report dataset size without quantifying collection labor. Unverified evidence is excluded from confirmed-omission claims. An unreported quantity is not zero, and absence of reporting does not make a dimension inapplicable.

\subsection{Baseline Quality}

A paper can report a resource clearly without establishing how much of it is added by the proposed method. We therefore assess reporting completeness separately from comparison quality. Performance comparisons are examined for consistent tasks, dataset splits, metrics, training data, tuning budgets, and model configurations. Resource comparisons also require compatible hardware, workloads, and measurement procedures. Where robustness is tested, the missing-input or corruption conditions and any permitted adaptation must be considered.

The comparator depends on the claim. It may be a unimodal model, another fusion design, a different pairing budget, or a model without reconstruction. When sensor configurations differ intentionally, their sensing requirements are part of the comparison. When several design choices change together, the result concerns the complete configurations rather than an isolated algorithmic effect. A component timing establishes that component's runtime; it establishes additional overhead only when a suitable reference is available. Performance and resource measurements must correspond to the same evaluated configurations, and claims remain limited to the stages included.

\subsection{Synthesis Strategy}

The synthesis first examines the evidence in individual papers, then identifies recurring requirements, reporting gaps, and cost transfers within each technique family. Sections~\ref{sec:fusion-cost} and~\ref{sec:alignment-cost} use representative studies to explain these patterns. Section~\ref{sec:missing-cost} additionally reports coverage counts for its core physical-sensing sample. Those counts apply to that sample; they are not prevalence estimates for the other families or the wider literature. Papers discussed in multiple sections are not independent observations.

Numerical trade-offs are interpreted within their experimental settings rather than pooled across incompatible hardware or metrics. Direct measurements, estimates, proxy values, and qualitative descriptions support different conclusions. In particular, a reduction in labels, paired examples, or model size does not establish an unmeasured reduction in labor, energy, or total system cost. The synthesis therefore asks what is reported, which lifecycle stages carry the requirements, and whether the comparison supports the claimed benefit. This connects the three technique sections without assuming that their available evidence supports a common efficiency ranking.

\section{Cost Reporting in Fusion Techniques}
\label{sec:fusion-cost}

Sensor fusion combines information from multiple sensors to make a prediction or estimate that would be difficult to obtain from one sensor alone. Early fusion combines inputs, intermediate fusion combines extracted features, and decision-level fusion combines separate predictions~\cite{fusion_mmtm}. These approaches introduce different requirements. Feature fusion may require a separate encoder for each modality, while decision fusion may require several complete predictors. Attention, gating, and graph-based methods add mechanisms for deciding which information to combine~\cite{fusion_attn,fusion_hamlet,fusion_gat}. Due to this, the cost of fusion includes both the combination mechanism and the pipeline required to obtain its inputs.

Across the reviewed studies, selected training and deployment costs are quantified, while acquisition, annotation, preprocessing, and integration effort remain less completely accounted for. Following the reporting evidence codebook in Section~\ref{sec:evidence-codebook},
we assess individual cost dimensions using direct measurements, numerical estimates, proxy values, and qualitative descriptions. An exact parameter count is a proxy value for resource consumption, whereas elapsed training time on named hardware is a direct measurement. The discussion uses wearable and embedded studies as its core, with broader multimodal methods and benchmark results providing comparisons where their cost mechanisms are relevant.

\subsection{Computational Costs in Training and Deployment}
\label{sec:fusion-computation}

The reviewed methods vary in what they make visible about computation. AttnSense, Attend and Discriminate, HAMLET, and Multi-GAT describe architecture or training configurations, including attention mechanisms, training schedules, and computing hardware~\cite{fusion_attn,fusion_attend,fusion_hamlet,fusion_gat}. These descriptions help explain the workload, but are not measurements of the incremental resources needed to obtain their performance gains. For example, Attend and Discriminate specifies 300 training epochs and a batch size of 256~\cite{fusion_attend}. These proxy values describe the training recipe, but do not establish its elapsed time, energy consumption, or the full cost of tuning.

Other studies provide direct resource comparisons. DeepConvLSTM requires 340.3 minutes to converge on the reported OPPORTUNITY task, compared with 282.2 minutes for its CNN baseline~\cite{fusion_deepconv}. These timings are direct measurements within the stated GPU experiment. The recurrent model contains 999,122 parameters, compared with 7,445,458 for the baseline. This demonstrates why structural model size cannot establish execution cost. Low-rank Multimodal Fusion provides another comparison: on a Quadro K4200, its measured training throughput is 1,134.82 examples per second, compared with 340.74 for Tensor Fusion Network~\cite{fusion_lmf}. MFAS additionally reports 150.91 hours of architecture search using four P100 GPUs on NTU RGB+D~\cite{fusion_mfas}. Together, these studies show that computational costs are quantified during model development as well as deployment, and that parameter count alone can miss differences in training and search effort

Deployment cost reporting varies between direct resource measurements and proxy values, such as operation counts, sensor counts, and model size. DeepSense uses an external monitor to measure Intel Edison energy, providing a direct energy measurement within the reported device boundary~\cite{fusion_deepsense}. MMTM and Attention Bottlenecks instead provide FLOP-based comparisons of fusion designs~\cite{fusion_mmtm,fusion_mbt}. CoSS reports reductions in selected sensors, sampling rates, and model size~\cite{fusion_coss}. These proxy values expose structural or input reductions, but do not directly establish device latency or battery life. Deep Fused Lasso Net makes the assumption particularly clear by using selected sensor count to represent the energy trend under equal sensor working power~\cite{fusion_lasso}. These studies show that deployment reporting can quantify reductions in computation or sensing without establishing the resulting savings in device energy, latency, or battery life.

\subsection{Data Preparation and Implementation Requirements}
\label{sec:fusion-preparation}

The data needed by fusion can require additional preparation before the evaluated model receives its inputs. Rayatdoost et al. compute EEG spectral features, convert them into topographic images, and extract facial action units, head pose, and gaze before applying gated fusion~\cite{fusion_eeg}. COCOA similarly relies on temporally aligned cross-modal windows to construct positive contrastive pairs~\cite{fusion_cocoa}. These workflows provide qualitative descriptions of processing requirements, while numerical window and feature configurations provide proxy values for their scale. COCOA also analyzes the complexity of its contrastive comparisons, providing an operation-count proxy for the training objective. This does not measure the resources needed to collect, align, and prepare the data or execute the complete encoder pipeline.

Acquisition and annotation reporting shows a similar distinction between describing work and quantifying its burden. HabitSense reports 768 recording hours from 15 participants and describes a dedicated annotation platform and companion event-reporting application~\cite{fusion_habit}. Recording volume is a proxy value for acquisition burden, while the tooling discussion qualitatively describes implementation work. Total annotation person-hours are not reported in the inspected article. The absence of that quantity does not make the work insignificant. The related deployment framework from Booth et al. documents staff support, device failures, and recovery procedures that affect usable data~\cite{booth2019}. Booth et al. describe operational requirements that model-level measurements do not capture, although they do not quantify the additional burden attributable to fusion.

\subsection{Cost Transfers and Conditional Savings}
\label{sec:fusion-transfers}

Lower downstream cost may depend on additional work performed earlier in the lifecycle. Cosmo separates cloud pretraining from edge adaptation, reporting 101.19 and 25.93 minutes respectively at its 1\% label setting~\cite{fusion_cosmo}. MultiHGR also distinguishes shared pretraining from task-specific adaptation and evaluates reuse across tasks~\cite{fusion_multihgr}. These are direct timing measurements with clearly separated lifecycle stages. ColloSSL provides a useful boundary case: multiple devices contribute data during training, but prediction occurs on one device. Its discussion acknowledges longer training while noting that this work occurs offline~\cite{fusion_collo}. The discussion qualitatively acknowledges an upstream burden without measuring its magnitude or establishing a reduction in total cost. ColloSSL illustrates how using multiple devices during training can move resource requirements into development, even when the deployed model uses only one device

Adaptive sensing can reduce operating costs, but evaluating its savings requires accounting for both the selected sensing configurations and the overhead of choosing between them. CAFS, AMSER, ISCA, and activity-aware physiological prediction reduce or reconfigure sensing and processing according to selected features, signal quality, or context~\cite{fusion_cafs,fusion_amser,fusion_isca,fusion_activity}. Their evidence should remain distinct. CAFS directly profiles processing energy on a specified microcontroller, assumes acquisition energy from prior measurements, and estimates adaptive totals from mode probabilities. Activity-aware prediction similarly presents model-based estimates of current consumption alongside prediction error. ISCA explicitly measures controller overhead, reporting about 20 microseconds during learning, excluding prediction execution, and 7.3 microseconds during exploitation. These controller measurements make particular operating costs assessable, but do not by themselves price the full collection, profiling, and predictor-development process.

The MultiBench evaluation further demonstrates why training and deployment must remain separate. It supplies numerical training-time, process-memory, and inference results, including a reported approximately threefold training-time increase for Gradient-Blending in its Kinetics comparison~\cite{liang2021}. However, its parameter-counting protocol excludes transient modules created during search or weight estimation. This benchmark evidence supports comparative computational analysis, while also showing that even a systematic measurement framework has boundaries that affect interpretation.

\subsection{Findings Synthesis}
\label{sec:fusion-synthesis}

The reviewed studies make selected computational costs assessable, but leave the effort needed to obtain usable inputs less completely quantified. DeepConvLSTM shows that fewer parameters can accompany longer training, LMF demonstrates a measured throughput improvement, and MFAS exposes substantial search effort~\cite{fusion_deepconv,fusion_lmf,fusion_mfas}. Dataset sizes, label fractions, sensor counts, and operation counts provide useful proxy values, but cannot establish acquisition labor, annotation effort, or device energy. Table~\ref{tab:fusion-cost} summarizes representative evidence by cost dimension; it does not assign an overall reporting grade to each paper or estimate reporting prevalence across the field.

Fusion also places different requirements at different lifecycle stages. Modality-specific encoders, feature extraction, and adaptive controllers add processing, while synchronized recordings and annotation tools add preparation and implementation work~\cite{fusion_eeg,fusion_cocoa,fusion_habit,fusion_isca}. Pretraining can reduce later adaptation requirements, particularly when reused across tasks, but shifts some of the investment upstream~\cite{fusion_cosmo,fusion_multihgr}. Similarly, selecting fewer sensors may reduce recurring acquisition costs while introducing profiling and control requirements. These mechanisms explain why an inference-only evaluation cannot account for every additional resource needed to obtain a reported gain.

Whether the gain justifies the additional burden can therefore be judged only within a stated comparison. LMF's throughput results and ISCA's controller timings support specific computational conclusions; estimated energy budgets in CAFS and activity-aware prediction depend on their acquisition and operating assumptions~\cite{fusion_lmf,fusion_isca,fusion_cafs,fusion_activity}. Stronger comparisons would report performance and resource changes for the same configurations, using matched tasks, hardware, and measurement procedures, while distinguishing shared development work from incremental costs. The evidence supports quantitative conclusions about both development and deployment, rather than the claim that only deployment costs are reported. It does not support a general ranking of fusion techniques by total lifecycle cost. The reviewed literature quantifies selected training and deployment costs, but provides less complete accounting of data acquisition, annotation, and integration effort. These gaps limit our ability to determine whether fusion’s performance gains justify its additional resource requirements, or whether apparent savings shift costs to another stage of the lifecycle. Assessing that trade-off requires matched performance–cost comparisons with explicit boundaries across development and deployment.

\begin{table*}[t]
\centering
\caption{Representative cost-reporting evidence in fusion studies. Evidence types apply to the named dimension and evaluation boundary, not to the paper as a whole.}
\label{tab:fusion-cost}
\small
\setlength{\tabcolsep}{4pt}
\renewcommand{\arraystretch}{1.15}
\begin{tabularx}{\textwidth}{@{}>{\raggedright\arraybackslash}p{0.16\textwidth}>{\raggedright\arraybackslash}p{0.19\textwidth}>{\raggedright\arraybackslash}p{0.17\textwidth}>{\raggedright\arraybackslash}X@{}}
\toprule
Study & Cost dimension & Evidence type & Reported result and boundary \\
\midrule
DeepConvLSTM~\cite{fusion_deepconv} & Training time; model size & Measured time; parameter proxy & 340.3 vs.\ 282.2\,min; 999,122 vs.\ 7,445,458 parameters in the reported GPU comparison. \\
LMF~\cite{fusion_lmf} & Training throughput & Direct measurement & 1,134.82 vs.\ 340.74 examples/s on a Quadro K4200; excludes a complete tuning budget. \\
MFAS~\cite{fusion_mfas} & Architecture search & Direct measurement & 150.91\,h using four P100 GPUs for NTU RGB+D; covers search rather than the complete lifecycle. \\
MBT; CoSS~\cite{fusion_mbt,fusion_coss} & Operations; input and model size & Proxy values & Operation counts, selected sensors, sampling rates, or model reductions do not directly measure device energy. \\
CAFS~\cite{fusion_cafs} & Processing; adaptive energy budget & Measurements and estimates & Processing is profiled; acquisition assumptions and mode probabilities enter calculated energy totals. \\
ISCA~\cite{fusion_isca} & Controller execution & Direct measurement & About 20\,$\mu$s during learning, excluding prediction execution; 7.3\,$\mu$s during exploitation. \\
COCOA~\cite{fusion_cocoa} & Contrastive objective complexity & Operation-count proxy & Covers contrastive comparisons rather than data preparation or the complete encoder pipeline. \\
ColloSSL~\cite{fusion_collo} & Additional training & Qualitative description & Acknowledges longer offline training without measuring its duration; inference-cost equivalence is expected. \\
HabitSense~\cite{fusion_habit} & Collection; tooling; annotation labor & Proxy; qualitative description; not reported & 768 recording hours from 15 participants; custom tools described; total annotation person-hours not reported. \\
\bottomrule
\end{tabularx}
\end{table*}

\section{Cost Reporting in Cross-Modal Alignment}
\label{sec:alignment-cost}
Cross-modal alignment establishes correspondence between observations collected by different sensors or between the representations learned from them. Temporal synchronization makes recorded streams comparable in physical time, whereas representation alignment encourages encoders to represent related observations consistently. Both can support multimodal recognition, but they incur costs at different stages: instrument setup, calibration, data cleaning, paired-data collection, model pretraining, and sometimes inference. This section examines what the literature measures about these requirements.

\subsection{Temporal Synchronization and Preprocessing}
\label{sec:alignment-temporal}
Multisensor recordings commonly differ in device clocks, sampling frequencies, transport latency, and signal quality. A system must establish timestamps or correspondences before constructing aligned training windows~\cite{wang2026behav2need}. Booth et al. describe the selection, deployment, and management of devices in naturalistic longitudinal studies, where coordination and maintenance become part of data acquisition rather than model training alone~\cite{booth2019}. The Lab Streaming Layer (LSL) provides a software infrastructure for recording heterogeneous streams, estimating clock offsets, and correcting timestamps~\cite{R34}. Open Sync Board instead provides hardware-assisted timing signals for physiological setups~\cite{R35}. OpenSync offers an extensible software platform for integrating physiological, behavioral, and task-event measures~\cite{A_OpenSync}, while Li et al. implement application-layer time alignment on commercially available Bluetooth Low Energy platforms~\cite{A_BLESync}. These examples illustrate different implementation boundaries: purchasing timing hardware, adapting a software platform, and implementing protocol-level coordination cannot be assumed to require equivalent hardware or engineering effort. These studies document mechanisms and integration requirements, but do not quantify the engineer-hours needed to integrate devices, check connections, or validate a recording session.

Synchronization cost also depends on whether alignment is established by hardware timing, software timestamps, a shared signal feature, or subsequent optimization. Hardware triggering may demand additional interfaces and calibration, while retrospective alignment may require filtering, interpolation, matching, and validation. A meaningful accounting would therefore report the hardware and software tools employed, raw recording duration, usable synchronized duration, rejected pairs or windows, and time spent configuring and validating the pipeline. Software-based synchronization may avoid dedicated timing hardware, but may introduce additional implementation and validation requirements, as illustrated by application-layer synchronization over Bluetooth Low Energy (BLE)~\cite{A_BLESync}. Synchronization preprocessing can also reduce the amount of usable training data when recordings are discarded due to poor signal quality or alignment errors, yet this loss is not captured by timing-accuracy metrics alone~\cite{R36}.

\subsection{Representation Alignment and Contrastive Learning}
\label{sec:alignment-representation}
Representation alignment operates on features rather than device clocks. It typically introduces modality-specific encoders, projection or aggregation layers, objectives coupling embeddings across modalities, and a training procedure for forming corresponding examples. ColloSSL exploits unlabeled, time-synchronous data from multiple worn devices, choosing collaborating devices and constructing contrastive examples to learn a representation for activity recognition~\cite{fusion_collo}. Its reduction in reliance on manually labeled examples is therefore conditional on access to concurrent recordings from those devices. It does not establish a comparable reduction in the cost of acquiring, synchronizing, storing, or curating those recordings.

COCOA constructs cross-modal contrastive objectives for synchronized sensor observations and analyzes the operations required for contrasting multiple modalities and batch elements~\cite{fusion_cocoa}. Its reported comparison complexity is $O(V^2N+VN^2)$ rather than the $O(V^2N^2)$ form of an exhaustive pairwise comparison, where $V$ denotes the number of modalities and $N$ the batch size. This is a useful algorithmic resource proxy, but it is not a measurement of wall-clock training time, GPU memory, power, or whole-model computational cost. In particular, modality encoders and data loading can remain substantial even when the comparison objective is cheaper. Cosmo studies contrastive fusion in a small-data activity-recognition regime~\cite{fusion_cosmo}; its data-efficiency motivation similarly needs to be separated from the compute, modality collection, and tuning required to obtain the reported recognition results. MACL likewise contrasts different synchronized sensing modalities as distinct views of the same activity, rather than generating every contrastive view through standard single-stream augmentations~\cite{A_MACL}. That design changes augmentation and view construction, but a comparison with conventional augmentations is not, by itself, a measurement of total GPU time or preprocessing labor.

CroSSL uses latent masking instead of explicit contrastive negative-pair sampling and reports 100 self-supervised training epochs and 50 supervised epochs~\cite{R24}. Similarly, a negative-free skeleton--IMU approach eliminates negative-pair sampling through an embedding correlation objective~\cite{A_NegFree}. Although these methods may reduce certain computational requirements, neither establishes a reduction in total training cost through matched runtime or energy measurements. This illustrates why architectural simplifications and training configurations should not be treated as direct evidence of resource savings.

Alignment to existing pretrained spaces introduces another kind of upstream dependency. IMU2CLIP projects inertial recordings toward video and text representations obtained through CLIP-style pretrained components~\cite{A_IMU2CLIP}. Its cross-modal functionality depends on suitable IMU--video/text correspondence and the prior representation-learning infrastructure; the cost of training or obtaining those components should be distinguished from training the new inertial encoder. MoBind instead aligns IMU signals with pose sequences extracted from video, using body-part correspondence and token-, local-, and global-level contrastive objectives for fine-grained matching~\cite{A_MoBind}. Its documented implementation includes pose extraction and dataset-specific cached representations~\cite{A_MoBind}. These steps establish concrete preprocessing dependencies, but code and pipeline descriptions are qualitative evidence of complexity, not measured person-hours.

Babel provides more concrete resource measurements, reporting approximately 20 hours of alignment training on two NVIDIA A100 GPUs for six modalities~\cite{R27}. It also distinguishes the inference latency of its alignment module (10.1\,ms) from that of its pretrained IMU encoder (182.4\,ms). While these measurements provide insight into alignment-specific computational costs, they exclude upstream encoder training and multimodal data acquisition. Thus, even relatively detailed resource reporting may not capture the full development cost of cross-modal alignment.

\subsection{Paired Versus Unpaired Data Assumptions}
\label{sec:alignment-pairing}
Alignment studies differ in what correspondence they assume is available. \emph{Fully paired} data contain identified cross-modal examples for the observations used in joint training; \emph{partially paired} data combine a smaller paired subset with modality-specific observations; \emph{synchronized but unlabeled} data share temporal correspondence without downstream activity labels; and \emph{unpaired} data lack observation-level cross-modal matches. These distinctions matter because eliminating activity labels does not eliminate synchronization, and reducing the number of paired examples does not necessarily reduce the amount of unimodal recording required.

InfoMAE reduces the amount of paired multimodal data required for alignment, demonstrating strong performance with only 5\% of the available paired data~\cite{R26}. Similarly, Babel relaxes the need for fully paired multimodal datasets through expandable modality alignment~\cite{R27}. However, these approaches still require pretrained encoders, additional training, and some form of cross-modal correspondence. Other methods, such as ColloSSL and COCOA, rely on synchronized but unlabeled observations~\cite{fusion_collo,fusion_cocoa}, while CrossAR and MESEN use additional modalities during training to improve downstream recognition~\cite{A_CrossAR,R25}. These methods illustrate how reducing labeling or pairing requirements can shift costs toward pretraining, data preparation, and cross-modal supervision.

Importantly, reductions in labeled or paired examples do not necessarily translate into lower overall development costs. Studies may report the number of training pairs or label fractions without quantifying the effort required to collect, synchronize, or preprocess those observations. Fully unpaired methods can avoid direct sample correspondence but may introduce additional matching computation and modeling assumptions, as illustrated by Xi et al.~\cite{A_Unpaired}. Therefore, evaluating pairing efficiency requires accounting for both the data requirements and the additional resources needed to achieve alignment.
\begin{table*}[t]
\centering
\caption{Selected measurements and resource proxies in cross-modal alignment. Each result applies to its reported stage and setup, not total lifecycle cost.}
\label{tab:alignment-cost}
\small
\setlength{\tabcolsep}{4pt}
\renewcommand{\arraystretch}{1.16}
\begin{tabularx}{\textwidth}{@{}p{0.19\textwidth}p{0.28\textwidth}X p{0.22\textwidth}@{}}
\toprule
\textbf{Study / method} & \textbf{Reported result} & \textbf{Supported conclusion} & \textbf{Remaining limitation} \\
\midrule
Xiao et al.~\cite{R36} & Mean delay 0.29 to 0.13\,s; retained samples 100\% to 43\% across quality thresholds. & Better measured timing with stricter filtering reduces the usable fraction in this evaluation. & Acquisition and calibration labor; cost to replace excluded recordings. \\
COCOA~\cite{fusion_cocoa} & $O(V^2N+VN^2)$ contrastive comparison complexity vs. $O(V^2N^2)$ exhaustive comparisons. & Lower theoretical comparison scaling for the analyzed objective. & Actual training time, encoder compute, memory, energy. \\
CroSSL~\cite{R24} & 100 self-supervised epochs; 50 supervised epochs; tuned VICReg coefficients. & Documents training schedule and optimization requirements. & Matched GPU-hours, tuning cost, total energy. \\
InfoMAE~\cite{R26} & At 5\% paired MOD data: 0.8828 accuracy vs. FOCAL 0.8694 and GMC 0.8614. & Higher accuracy at a specified low-pair operating point. & Unimodal pretraining cost; expense of obtaining pairs. \\
Babel alignment~\cite{R27} & About 20 hours on two A100 GPUs to align six modalities. & Concrete alignment-stage compute configuration and duration. & Training of pretrained encoders; data acquisition and preparation. \\
Babel inference~\cite{R27} & IMU alignment 10.1\,ms vs. encoder 182.4\,ms on A100; 1.1\,GB stored weights. & Alignment-module runtime and model storage measured within the reported system. & Physical sensing energy and representative embedded-target costs. \\
\bottomrule
\end{tabularx}
\end{table*}

\subsection{Findings Synthesis}
\label{sec:alignment-synthesis}
Table~\ref{tab:alignment-cost} summarizes representative alignment measurements and their limitations. Synchronization studies often report timing accuracy or data retention, while representation-learning studies emphasize pairing budgets, computational complexity, and training or inference resources. However, these measurements do not capture total lifecycle costs, particularly engineering effort, data acquisition, and preprocessing requirements~\cite{A_BLESync,A_OpenSync,A_IMU2CLIP,A_MoBind,A_CrossAR}.

For \textbf{RQ1}, studies vary substantially in how they report costs. Xiao et al. measure synchronization accuracy and data retention, COCOA analyzes computational complexity, CroSSL reports training configurations, and Babel provides explicit training time and inference measurements~\cite{R36,fusion_cocoa,R24,R27}. These metrics describe different resource requirements and cannot be directly compared. Reporting completeness must therefore be assessed separately across sensing, preprocessing, paired data, training, and deployment.

For \textbf{RQ2}, alignment methods can shift costs rather than eliminate them. Data filtering may improve synchronization quality while reducing usable recordings, and label-efficient representation learning still requires source data and pretraining~\cite{R36,fusion_collo,R26}. Similarly, expandable alignment and negative-free methods may reduce pairing or sampling requirements while retaining substantial training and integration needs~\cite{R27,R24,A_NegFree}. Methods relying on pretrained representations or vision-based supervision introduce additional upstream dependencies~\cite{A_IMU2CLIP,A_MoBind,A_CrossAR}. These examples highlight the importance of reporting both resource savings and the additional costs incurred to achieve them.

For \textbf{RQ3}, the strongest comparisons remain limited to specific experimental conditions. InfoMAE evaluates performance under different paired-data budgets, Xiao et al. measure synchronization quality against data retention, and Babel reports component-level inference latency~\cite{R26,R36,R27}. While these results support meaningful stage-specific conclusions, they do not establish the total cost of different alignment approaches. Future work should report paired-data acquisition and retention, synchronization and annotation effort, end-to-end training resources, and deployment energy or latency alongside matched performance baselines.

\section{Cost Reporting in Missing-Modality Learning}
\label{sec:missing-cost}
A multimodal model may encounter missing sensors during training or after deployment. Researchers address this problem by training models on incomplete inputs, reconstructing missing signals, using extra sensors only during training, or adapting models to a new sensor configuration. Each approach can improve recognition, but the resource requirements are different. This section examines the reported requirements for training, inference, data collection, and deployment, and whether the measurements support comparisons between methods. A reported requirement is not always a measured cost: naming a GPU or listing model parameters does not establish the training time, energy, or monetary expense.

\subsection{Types of Missingness}
\label{sec:missing-types}
The first distinction is between missing data in an experiment and an absent sensor in a deployed system. CroSSL tests missing inputs during training, inference, and both stages. LSM-2 also addresses gaps inherited from wearable recordings, distinguishing them from values deliberately masked for training~\cite{R24,M12}. Sagha et al. simulate loss of sensor packages, while Saeed et al. remove groups of features representing different sensors~\cite{M56,M08}. These experiments test whether a model can still make predictions. They do not, on their own, measure what happens to sensor power, communications, or maintenance when physical hardware fails or is removed. The engine-diagnostics study similarly uses real gaps in industrial records but evaluates modality dropout in a controlled prediction setting~\cite{M24}.

A sensor can also be omitted intentionally. RF-Pose uses video supervision during training and estimates pose from RF signals at inference~\cite{R48}. WHIP instead handles different combinations of wearable devices that a person may have available~\cite{M29}. This matters for cost accounting: collecting an extra modality during training is a development requirement, while operating an additional sensor at inference can be a recurring deployment requirement. The two should not be counted as the same expense.

\subsection{Modality Dropout and Robust Training}
\label{sec:missing-robust}
One way to handle missing inputs is to expose a model to incomplete sensor combinations during training. CroSSL masks learned sensor representations, de Jong et al. train on partial radar--video inputs, and PhysioOmni combines masked physiological pretraining with downstream learning~\cite{R24,M14,M05}. Other methods change how the available inputs are combined: ADAPT aligns sensor representations to a reference modality, ST-MVDNet uses teacher--student consistency, and t-READi includes separate training for missing sensors~\cite{M03,M18,M17}. These approaches can handle missing inputs without running a separate reconstruction model at inference. Their training procedures differ, and some also require the system to handle multiple input configurations.

The reported training costs vary in how they are measured. CroSSL specifies 100 epochs of self-supervised training and 50 epochs of downstream training, but those settings do not establish elapsed training time~\cite{R24}. VCR reports approximately 11.67 GPU-hours for pretraining and estimates about 2,400 GPU-hours for the wider research project, including experiments beyond that training run~\cite{M23}. AliAd benchmarks the time required for its loss and optimization steps over 450 batches and analyzes how the computation scales with the number of sensor views~\cite{M31}. AliAd measures specific training operations, whereas VCR reports both a pretraining run and a broader development effort. These figures describe different stages of work and should not be treated as interchangeable training costs.

Another option is to train separate models for different missing-sensor patterns. Sekiguchi et al. use configuration-specific ensembles, whereas AliAd routes information through experts within one model~\cite{M25,M31}. The ensemble approach requires multiple trained model sets; AliAd has its own routing and optimization work. A cost comparison would need matched measurements of training, storage, model loading, and inference; the reported results do not establish which approach is cheaper overall.

\subsection{Imputation and Generative Reconstruction}
\label{sec:missing-reconstruction}
Reconstruction methods estimate information from a missing sensor using the remaining inputs. The estimate may be a classifier output, a set of features, a raw signal, or a learned representation. Sagha et al. estimate missing classifier outputs, Saeed et al. reconstruct missing sensor features, and virtual-IMU generation predicts inertial data from sEMG~\cite{M56,M08,R04}. PhysioME reconstructs missing physiological tokens, while VCR explicitly separates shared information that can be estimated from information unique to the absent modality~\cite{M04,M23}. LSM-2 also learns to use incomplete wearable recordings, although its downstream classifier does not always have to run a separate reconstruction step~\cite{M12}. Whether reconstruction runs only during training or during each prediction determines where its computation is incurred.

Shdefat et al. report software runtime for activity recognition from smartphone sensors. On their experimental computing platform, the pipeline takes $6.350\pm0.090$\,ms per sample, comprising $3.550\pm0.050$\,ms for synthesis, $1.750\pm0.030$\,ms for feature extraction, and $1.050\pm0.050$\,ms for classification~\cite{M02}. Synthesis accounts for 55.9\% of that measured runtime. This is not the additional latency caused by reconstruction: the authors do not report an otherwise matched pipeline without the generator. The timing also excludes phone-level sensor acquisition, operating-system overhead, and battery use. CognifySSL reports a separate encoder latency below 90\,ms per window on an M1 Max laptop, which likewise does not measure the energy cost of a complete wearable system~\cite{M01}. Both measurements describe specific software components rather than complete device operation.

Reconstruction is not always beneficial. In robotic manipulation, Lee et al. detect and reject corrupted RGB, depth, or force inputs, then use the remaining modalities to estimate a joint representation. Some corruption conditions show little or no benefit from compensation~\cite{M19}. A useful resource comparison must therefore measure both the task performance and the processing cost with and without reconstruction under the same missing-input condition.

\subsection{Knowledge Distillation and Training-Only Modalities}
\label{sec:missing-training-only}
Some methods use extra modalities to develop a model that later needs fewer inputs. RF-Pose and RF-Pose3D use camera-derived supervision to learn RF-based pose estimation~\cite{R48,M55}. MESEN uses multimodal self-supervised pretraining followed by unimodal fine-tuning~\cite{R25}. Babel learns aligned representations for several sensor types and supports unimodal as well as multimodal downstream tasks, although alignment rather than sensor-failure recovery is its main goal~\cite{R27}. These methods differ in how they learn, but all illustrate why development requirements must be separated from deployment requirements. The extra sensors, paired recordings, teacher models, or pretraining computation remain part of the system's development cost even when they are absent from the final device.

COMODO provides a direct comparison within the IMU-student setting. The paper reports 78.8\% mean top-1 accuracy for COMODO and 75.2\% for IMU2CLIP, both at 75.7\,ms CPU inference latency at the displayed precision~\cite{M06}. This supports an accuracy improvement at equal \emph{reported} student latency. It does not establish identical execution times beyond the reported precision. The video TimeSformer teacher has a much higher reported latency of 3,590.3\,ms, but it uses a different model and input modality, making that a comparison between sensing configurations rather than an isolated algorithm change. COMODO also reports student-training time using cached video features, excluding some upstream preparation work.

MESEN measures another stage of the system. On Jetson Nano, it reports 1.67$\times$ and 1.54$\times$ faster fine-tuning, with 27.2\% and 32.2\% lower energy than Labeltrain for the evaluated accelerometer and gyroscope conditions~\cite{R25}. These are fine-tuning results; they do not include the earlier multimodal pretraining. Babel reports roughly 20 hours using two A100 GPUs for six-modality alignment, excluding creation of its pretrained encoders~\cite{R27}. XTinyHAR instead reports deployment measurements: 3.1\,ms and approximately 1.8\,mJ per inference on Raspberry Pi 4B, and 1.2\,ms and approximately 0.7\,mJ on Jetson Nano~\cite{M13}. Its energy values remain author-reported because the available description does not fully specify the instrumentation or idle-power treatment. These results concern different stages---model development, edge fine-tuning, and inference---and cannot be combined into one system-cost comparison.

\subsection{Parameter-Efficient and Missing-Input Adaptation}
\label{sec:missing-adaptation}
When sensor availability changes, a system may adapt an existing model instead of training another model from scratch. Parameter-efficient adaptation updates a small subset of the model weights. PhysioME uses low-rank adaptation in some physiological encoders, but its experiments do not isolate how much training time or energy that choice saves~\cite{M04}. t-READi likewise reduces model-switching overhead, but its model adaptation and missing-sensor training are separate mechanisms~\cite{M17}. Updating fewer weights does not automatically mean fewer operations or less memory at inference.

Image-based studies illustrate the distinction, although their results cannot be generalized directly to physical sensing. Reza et al. report 0.789 million trainable parameters in a model with 117.349 million total parameters, together with improved thermal-only segmentation accuracy~\cite{N06}. A surface-defect model also reports how much of its vision backbone is frozen~\cite{M57}. In FuseAdapt's three-input H100 benchmark, the model has fewer parameters than CMNeXt (3.91 million versus 10.30 million) but higher latency (21.05 versus 19.63\,ms) and peak memory (1.75 versus 0.75\,GiB)~\cite{M58}. Thus, parameter count alone cannot be used as a substitute for measured inference cost.

\begin{table*}[t]
\centering
\caption{Selected performance and resource evidence. Results refer to the reported evaluation stage, not total system cost. FuseAdapt is contextual imaging evidence.}
\label{tab:missing-cost}
\small
\setlength{\tabcolsep}{4pt}
\renewcommand{\arraystretch}{1.16}
\begin{tabularx}{\textwidth}{@{}
>{\raggedright\arraybackslash}p{0.19\textwidth}
>{\raggedright\arraybackslash}p{0.28\textwidth}
>{\raggedright\arraybackslash}X
>{\raggedright\arraybackslash}p{0.22\textwidth}
@{}}
\toprule
\textbf{Study / evaluated method} & \textbf{Reported result} & \textbf{Supported conclusion} & \textbf{Remaining limitation} \\
\midrule
COMODO vs. IMU2CLIP~\cite{M06} & 78.8\% vs. 75.2\% top-1 accuracy; 75.7\,ms CPU latency for both. & Higher accuracy at equal reported student inference latency. & Timing uncertainty, upstream teacher/training costs, device energy.\\
MESEN vs. Labeltrain~\cite{R25} & Jetson fine-tuning 1.67/1.54$\times$ faster; 27.2/32.2\% less energy. & Lower measured fine-tuning cost for the tested inputs. & Cost of multimodal pretraining and additional data.\\
Smartphone reconstruction~\cite{M02} & Synthesis: 3.55\,ms of 6.35\,ms total software runtime. & Reconstruction takes 55.9\% of the timed pipeline. & Added time relative to a no-generator model; phone energy.\\
AliAd~\cite{M31} & Per-batch loss timing; $O(VN^2)$ vs. $O(V^2N^2)$, where $V$ is views and $N$ is samples. & Training-operation timing and asymptotic scaling. & Full training time and energy.\\
XTinyHAR~\cite{M13} & Pi: 3.1\,ms, $\sim$1.8\,mJ; Jetson: 1.2\,ms, $\sim$0.7\,mJ. & Author-reported edge inference cost on two devices. & Comparable model baseline; details of power measurement.\\
FuseAdapt vs. CMNeXt~\cite{M58} (contextual) & 3.91M vs. 10.30M parameters; 21.05 vs. 19.63\,ms; 1.75 vs. 0.75\,GiB. & Fewer parameters but higher latency and memory in this H100 test. & Transfer to physical sensing; jointly matched accuracy--cost result.\\
\bottomrule
\end{tabularx}
\end{table*}

\subsection{Findings Synthesis}
\label{sec:missing-synthesis}
Table~\ref{tab:missing-cost} summarizes representative resource measurements and performance comparisons, showing what each result supports and which costs remain unmeasured.

For \textbf{RQ1}, the 24 core physical-sensing studies report resource-related information at different levels of detail. Hardware or computing configurations are described in 21 studies, data sources in all 24, labeling requirements in 13, and preprocessing or sensor integration in 18. Training or development information appears in 17 studies, including direct resource measurements in 4; inference or deployment information appears in 11, including direct measurements in 6. Three studies also describe operational requirements such as calibration or model switching.

These results show that the studies provide substantial information about their experimental setups and resource requirements, but direct measurements of resource consumption are less common. For example, specifying a GPU does not establish training time or energy consumption, and reporting dataset sizes or labeled-data fractions does not quantify collection or annotation effort. The reviewed studies support comparisons of specific computational and operational costs, but their measurements generally cover individual stages, making it difficult to assess resource requirements across both development and deployment.

For \textbf{RQ2}, the methods place costs at different stages. Robust training requires the model to learn from incomplete inputs. Reconstruction at inference adds processing to predictions that need the missing information. Training-only modalities require upstream data, supervision, or pretraining, even if the deployed model uses fewer sensors. Adaptation can reduce the number of weights updated without reducing inference cost. Data collection and integration also matter beyond neural network runtime. LSM-2 uses a large historical wearable-data corpus, MESEN needs multimodal data during pretraining, and WHIP reports a one-minute calibration procedure for each capture session~\cite{M12,R25,M29}. The engine-diagnostics study reports that aligning separate data sources substantially reduces the usable matched sample population~\cite{M24}. These are reported data and integration requirements, not measurements of collection or engineering labor. Similarly, VCR's 11.67 GPU-hour pretraining run and approximately 2,400 GPU-hour estimate for the broader project cover different development activities~\cite{M23}.

For \textbf{RQ3}, a performance--cost comparison needs a stated baseline and a consistent definition of the measured resource. To isolate an algorithm's effect, the task, inputs, hardware, and measurement procedure should be controlled. When the intervention is a change in sensor configuration, the inputs can differ by design; the comparison must then account for the changes in sensing and operating requirements as well as model inference. COMODO and MESEN support specific stage-level improvements; the smartphone reconstruction study identifies a component cost without a matched no-generator alternative. RF-Pose3D reports 0.39\,s of measured processing and an approximately 87\,s estimate for a different implementation, so the ratio is not a measured speedup~\cite{M06,R25,M02,M55}. FuseAdapt provides a useful counterexample in contextual imaging: fewer parameters can still mean greater latency and peak memory~\cite{M58}. Overall, the studies support several clear, narrow findings, but not a general ranking of missing-modality methods by total cost.

\section{Cross-Technique Analysis: What Do Papers Actually Count?}
\label{sec:cross-technique}

Sections~\ref{sec:fusion-cost}--\ref{sec:missing-cost} identify useful cost evidence across fusion, alignment, and missing-modality learning, but the measurements cover different parts of the sensing pipeline. We compare representative studies using the evidence categories from Section~\ref{sec:evidence-codebook}: direct measurements (M), numerical estimates (E), resource proxies (P), and qualitative descriptions (Q). Table~\ref{tab:cross-technique-reporting} makes these distinctions explicit across technique families. It is an evidence comparison, not a reporting-prevalence estimate: the examples are not a common, exhaustively audited sample, and a missing entry does not establish that a resource was unreported in the underlying literature.

\subsection{What the Reported Quantities Establish}
\label{sec:reporting-completeness}

\begin{table*}[t]
\centering
\caption{Illustrative cross-technique evidence, classified by what is actually reported. M = direct measurement; E = modeled or numerical estimate; P = resource proxy or experimental budget; Q = qualitative requirement. Entries are selected examples, not exhaustive counts or prevalence estimates.}
\label{tab:cross-technique-reporting}
\small
\setlength{\tabcolsep}{4pt}
\renewcommand{\arraystretch}{1.12}
\begin{tabularx}{\textwidth}{@{}p{0.15\textwidth}p{0.22\textwidth}p{0.30\textwidth}X@{}}
\toprule
\textbf{Technique} & \textbf{Study} & \textbf{Evidence and cost boundary} & \textbf{What it does not establish} \\
\midrule
Fusion & DeepConvLSTM~\cite{fusion_deepconv} & M: training time on reported GPU setup; P: parameter count. & End-to-end data preparation or development effort. \\
Fusion & CAFS~\cite{fusion_cafs} & M: profiled processing energy; E: adaptive energy budget incorporating acquisition assumptions. & Directly measured whole-device battery savings. \\
Fusion & CoSS~\cite{fusion_coss} & P: sensors, sampling configuration, and model size. & Actual device energy or maintenance savings. \\
\midrule
Alignment & COCOA~\cite{fusion_cocoa} & P: analytical complexity of contrastive comparisons. & Whole-model training time or recording/synchronization effort. \\
Alignment & InfoMAE~\cite{R26} & P: fraction of available paired data; measured task performance. & Cost of obtaining pairs or pretraining unimodal encoders. \\
Alignment & Babel~\cite{R27} & M: alignment training duration on named GPUs; module-level latency. & Upstream encoder pretraining and acquisition costs. \\
\midrule
Missing-modality & MESEN~\cite{R25} & M: fine-tuning time and energy versus a stated baseline. & Earlier multimodal pretraining and collection costs. \\
Missing-modality & Smartphone reconstruction~\cite{M02} & M: synthesis and pipeline component runtimes. & Incremental latency versus a matched no-generator model. \\
Missing-modality & XTinyHAR~\cite{M13} & M: author-reported device inference latency and energy. & Total development cost or a matched model-level efficiency gain. \\
\bottomrule
\end{tabularx}
\end{table*}

Two patterns are apparent in the representative evidence. First, quantitative resource reporting is not confined to deployment. Fusion studies report training and architecture-search time, Babel reports alignment-stage training time, and MESEN measures downstream fine-tuning energy~\cite{fusion_deepconv,R27,R25}. Second, a numerical figure need not measure resource consumption. COCOA's comparison complexity, CoSS's model-size and sensor-configuration changes, and InfoMAE's paired-data fractions are useful proxies or experimental budgets, but none independently establishes device energy or the labor required to obtain usable recordings~\cite{fusion_cocoa,fusion_coss,R26}. Even direct measurements have boundaries: a component latency does not establish total system latency, and fine-tuning energy does not include earlier pretraining.

The least visible requirements in these examples concern acquisition and engineering effort. HabitSense documents recording scale and annotation infrastructure; synchronization studies describe the tools and validation needed to align sensor streams~\cite{fusion_habit,R34,R35,R36}. These accounts establish that preparatory work is required, but they do not necessarily quantify its person-hours or monetary cost. Thus, the central finding for \textbf{RQ1} is a difference in the \emph{kind and boundary} of reported evidence, not a defensible ranking of the three technique families by reporting completeness. Such a ranking would require the same eligibility rules and a completed paper-level audit for each family, with verified omissions distinguished from unchecked material.

\subsection{Where Resource Requirements Move}
\label{sec:cross-transfers}

A reported saving may shift requirements to another lifecycle stage. Adaptive fusion can reduce recurring sensing or processing while introducing controller execution and configuration profiling; CAFS and ISCA illustrate why both sides of that trade-off matter~\cite{fusion_cafs,fusion_isca}. In alignment, InfoMAE's reduced paired-data requirement depends on unimodal pretraining, while Babel's expandable alignment uses pretrained encoders and additional alignment training~\cite{R26,R27}. In missing-modality learning, MESEN and COMODO use multimodal data or video-derived supervision during development to support models operating with fewer inputs~\cite{R25,M06}.

These approaches can reduce a downstream requirement without eliminating upstream collection, preprocessing, or computation. The value of that trade-off also depends on how often development work can be reused. A pretrained encoder used across many applications has a different per-deployment burden from one retrained for each device or task. For \textbf{RQ2}, cost comparisons therefore need to identify both the resource saved and the stage where any additional requirement is incurred, as well as relevant reuse and operating-duration assumptions.

\subsection{What Makes a Performance--Cost Comparison Useful}
\label{sec:cross-comparability}

A cost measurement does not automatically isolate the extra cost of a method. The smartphone reconstruction study times its synthesis component, but lacks an otherwise matched pipeline without that component~\cite{M02}. MESEN, by contrast, compares fine-tuning resources with a stated baseline on the same edge platform, supporting a narrower conclusion about fine-tuning rather than total development cost~\cite{R25}. Likewise, reported improvements under reduced paired-data budgets or simulated missing sensors should not be interpreted as demonstrated reductions in acquisition labor or physical sensing energy~\cite{R26,R24}.

For \textbf{RQ3}, the strongest comparisons pair performance and resources for the same evaluated configurations, specify the baseline, and state which stages are included. Data reporting should distinguish raw recordings, retained synchronized windows, paired examples, and labels; computational reporting should distinguish training, pretraining, tuning, and inference; and device reporting should identify sensing and operational boundaries. When these measurements are absent or their sources have not been fully checked, the corresponding cost remains unresolved rather than zero.

Overall, the evidence supports specific stage-level trade-offs but not a general ranking of fusion, alignment, and missing-modality methods by total lifecycle cost. The cross-technique contribution is to show \emph{why} apparently similar efficiency claims often cannot be compared: they rely on different quantities, baselines, and lifecycle boundaries. A complete reporting-frequency audit is a natural next step, but the representative evidence already identifies what future studies must report to make their performance gains and resource requirements comparable.

\section{Conclusion}
\label{sec:conclusion}
Multimodal learning can improve recognition accuracy, robustness, and generalization, but these improvements do not necessarily come with lower resource costs. This survey examined how multimodal fusion, cross-modal alignment, and missing-modality learning introduce resource requirements throughout data collection, training, and deployment. These approaches can redistribute work across stages: fusion may require additional sensing and processing, alignment may depend on synchronized recordings and pretraining, and missing-modality learning may reduce inference inputs while adding training or reconstruction work.

A central finding is that reporting resource requirements is not the same as measuring their costs. Hardware specifications, dataset sizes, model parameters, and labeled-data fractions provide useful information, but they do not establish training time, energy consumption, or human effort. Direct measurements also have boundaries: model latency may exclude sensing and preprocessing, while fine-tuning time may exclude pretraining. Efficiency improvements must therefore be interpreted within the stages and components actually measured.

Meaningful comparisons also require appropriate baselines and consistent measurement conditions. Comparing algorithms under the same sensor configuration answers a different question from comparing configurations with different modalities. Future studies should make this distinction explicit and report performance alongside resource use across data preparation, model development, and deployment. More complete reporting would help determine whether a method reduces resource use, shifts costs between stages, or improves performance through additional expenditure—and when those benefits justify the additional requirements.

\bibliographystyle{ACM-Reference-Format}
\bibliography{sample-base}

\appendix

\end{document}